\documentclass[prb,twocolumn,amsfonts,amssymb,longbibliography,superscriptaddress]{revtex4-2}
\usepackage{graphicx}
\usepackage{float}
\usepackage{multirow}
\usepackage{epstopdf} 
\usepackage{bm}

\usepackage{dcolumn}
\usepackage{bm}
\usepackage{bbm,bbold}
\usepackage{color}
\usepackage{xcolor, soul}
\sethlcolor{green}
\usepackage{amsfonts}
\usepackage{amsmath}
\usepackage{mdframed}
\usepackage[normalem]{ulem}
\usepackage{mathrsfs}  
\usepackage[none]{hyphenat}
\usepackage{subfigure}
\usepackage{float}
\usepackage{physics}
\usepackage[colorlinks=true,citecolor=blue]{hyperref}
\usepackage{cleveref}
\hypersetup{colorlinks=true,citecolor=blue,linkcolor=blue,urlcolor=blue}

\usepackage{amsmath}
\usepackage[most]{tcolorbox}
\tcbset{colback=blue!5, colframe=blue!75!black, highlight math style={enhanced, colframe=blue, colback=blue!10, boxsep=2pt}}

\begin{document}
	\title{Quantum hydrodynamics of excitons in atomic monolayers }
   \author{Monu}
   \affiliation{Department of Physics, School of Engineering and Sciences, SRM University AP, Amaravati, 522240, India}
   
    \author{Vanik Shahnazaryan}
    \email{vanikshahnazaryan@gmail.com}
    \affiliation{School of Physics and Engineering, ITMO University, St. Petersburg 197101, Russia}
    \affiliation{Department of Physics, United Arab Emirates University, P.O. Box 15551 Al-Ain, United Arab Emirates}

  \author{Pankaj Bhalla}
  \email{monu_bijendra@srmap.edu.in, pankaj.b@srmap.edu.in}
   \affiliation{Department of Physics, School of Engineering and Sciences, SRM University AP, Amaravati, 522240, India}
   \affiliation{Asian Consortium on Computational Materials Science – Global Research Centre, SRM University AP, Amaravati, 522240, India}

\date{\today}

\begin{abstract}
      Hydrodynamic theory provides a framework for collective exciton transport, but conventional descriptions omit quantum corrections to the pressure and viscous stress. 
      Starting from a quantum many-body description of interacting excitons, we derive a Wigner--Boltzmann equation and obtain its hydrodynamic limit using the Moyal and Chapman--Enskog expansions. 
      This yields a Bohm-type contribution to the pressure tensor and the leading quantum correction to viscous stress. 
      We find that quantum corrections have little effect on the free expansion of an exciton cloud. 
      When a smooth potential guides the cloud into a narrow channel, however, its sharpened transverse density profile enhances the Bohm contribution and notably modifies the channel population and longitudinal density evolution. 
      The effect persists across variations in channel geometry, excitation conditions, and material parameters.
\end{abstract}

\maketitle

Spatially and time-resolved photoluminescence enables detailed characterization of exciton propagation, offering an optical window into collective transport in semiconductors.
In semiconductor quantum wells, such measurements have traced electrically induced drift \cite{Hagn1995}, long-distance diffusion \cite{Voros2005}, and controlled exciton fluxes \cite{High2008,Winbow2011,Rudolph2007,Grosso2009}.
Together with transport modeling, these observations revealed how scattering, disorder, cooling, and interactions shape the evolving exciton distribution \cite{Takahashi1996,Zhao2003,Ivanov2002,Ivanov2006,Remeika2009}.
In coupled quantum wells, the long lifetime of spatially indirect excitons allowed transport far beyond the excitation region \cite{Snoke2002,Gaertner2006}. 
Subsequent work also resolved density-dependent spreading in laterally confined channels \cite{Voegele2009}. 

Monolayer transition-metal dichalcogenides (TMDs) host tightly bound excitons at room temperature and provide an excellent platform for studying their transport \cite{Wang2018,Malic2023}. 
Early measurements established exciton diffusion in MoSe$_2$ and WSe$_2$ \cite{Kumar2014,Cui2014}.
Later studies addressed neutral excitons and trions \cite{Kato2016,Cadiz2018}, and the roles of the dielectric environment, disorder, and phonon scattering in transport \cite{Zipfel2020,Raja2019DielectricDisorder,Li2021Dielectric,Qi2021Flux}.
Long-lived dark excitons have been shown to exhibit unusual diffusion and interaction-driven spreading \cite{Wagner2021Diffusion,Chand2023DarkTransport}.
At high excitation densities, the photoluminescence profile broadens rapidly and can develop a ring-shaped halo, strongly suggesting outward exciton drift \cite{Kulig2018}. 
Proposed mechanisms for this drift include drag by nonequilibrium phonons \cite{Glazov2019} and thermal drift driven by spatial gradients in exciton temperature \cite{PereaCausin2019}.
Strain-induced exciton funneling in monolayers was proposed through a spatially varying band gap \cite{feng2012strain}. 
Strain-directed exciton transport has since been investigated experimentally, including both funneling and anti-funneling \cite{Rosati2021Antifunneling,Gelly2022Navigation,Kim2024StrainTransport}.
Local strain can steer exciton flow dynamically under a nanoscale tip \cite{moon2020dynamic}, while piezoelectric fields in strained nanobubbles can induce dipolar exciton interactions and nonlinear drift \cite{Shahnazaryan2021}. Substrates offer other geometries and mechanisms, from experimentally realized nanowire-induced strain channels \cite{Dirnberger2021} to proposed routing through spatially varying dielectric screening on a paraelectric substrate \cite{Shahnazaryan2019}.
Finally, an anomalous exciton Hall effect was observed in monolayer MoS$_2$ \cite{Onga2017}, while mechanisms for valley- and spin-selective transverse transport have been investigated theoretically \cite{GlazovGolub2020,Shubnic2024}.

The transport phenomena discussed above are of drift–diffusive character.
A hydrodynamic regime becomes possible when exciton–exciton collisions establish local equilibrium before scattering by phonons or disorder relaxes momentum. 
In this regime, $\tau_{\rm XX}\ll\tau_p$, where $\tau_{\rm XX}$ and $\tau_p$ are the exciton–exciton scattering and momentum-relaxation times, respectively. 
A similar hierarchy of scattering times was studied in electronic systems \cite{Gurzhi1968} and evidenced by viscous backflow in graphene \cite{Bandurin2016}. 
For excitons, ultrafast photoluminescence propagation in encapsulated MoS$_2$ was interpreted as evidence of hydrodynamic transport \cite{delAguila2023,glazov2023excitons}. 
This interpretation remains open, however, since guided light could produce a similar optical signal \cite{GlazovSuris2024}. 
In addition, viscous flow of interacting excitons in two-dimensional heterostructures has been derived using kinetic theory \cite{MantsevichGlazov2024}. 
Earlier hydrodynamic studies considered the expansion of bulk exciton gases and the dynamics of trapped Cu$_2$O paraexcitons \cite{LinkBaym1992,Sobkowiak2015}.

Here we use a Wigner kinetic description to derive hydrodynamic equations for interacting excitons, retaining quantum corrections through order $\hbar^2$. 
The classical limit recovers viscous exciton hydrodynamics \cite{MantsevichGlazov2024}, while the quantum terms modify both the equilibrium pressure and the viscous stress.
Related corrections have been derived for other quantum fluids \cite{BarlettiCintolesi2012,BrullMehats2010}. 
We examine their influence on transport in a nondegenerate two-dimensional exciton gas.

In a freely expanding cloud, the density varies smoothly and the quantum corrections are small. 
Confinement offers a way to increase their influence by creating a shorter density-variation scale. 
Strain induced by a nanowire beneath a monolayer has already been used to guide excitons along a quasi-one-dimensional channel \cite{Dirnberger2021}. 
Based on this geometry, we study a finite exciton cloud entering a smooth potential channel. 
We compare its classical and quantum-corrected evolution, and examine how the difference depends on the confinement, excitation conditions, and material parameters.

\begin{figure*}
    \centering
    \includegraphics[width=0.99\linewidth]{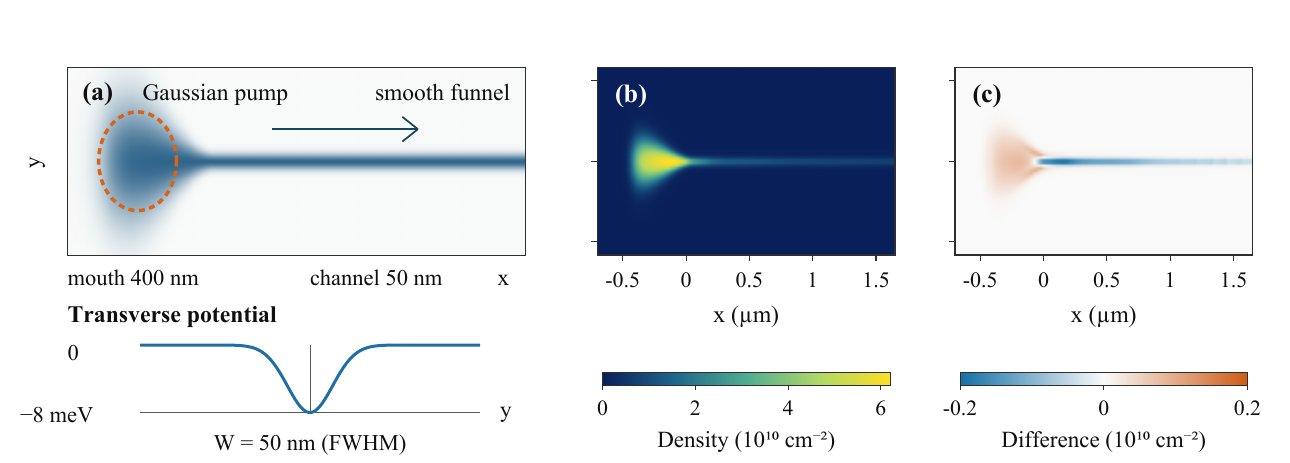}
    \caption{{\bf Exciton flow through a funnel-shaped confinement.} 
    (a) Schematic of an initially localized exciton cloud near the entrance to a narrow channel formed by a  smooth transverse potential (lower sketch) with depth $U_d=8$ meV and full width at half maximum $W=50$ nm. 
    (b) Exciton density at $t=50$ ps in the quantum-corrected calculation. 
    (c) Difference $n_{\rm qc}-n_{\rm cl}$ between the quantum-corrected and classical densities at $t=50$ ps. The quantum correction increases the density near the funnel entrance and reduces it within the downstream channel.}
    \label{fig:1}
\end{figure*}

\begin{figure}
    \centering
    \includegraphics[width=0.99\linewidth]{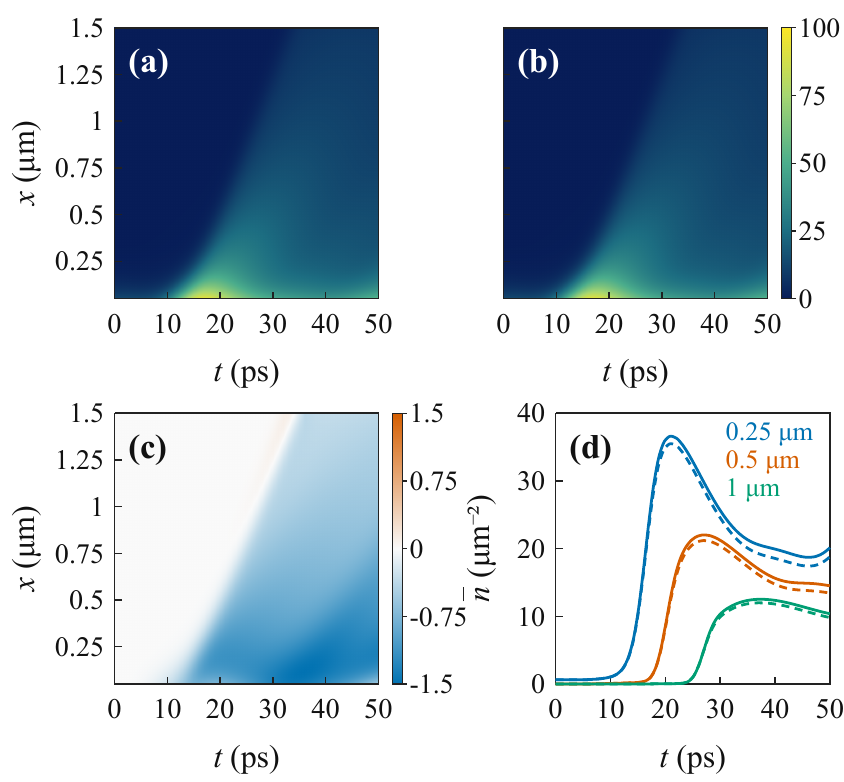}
    \caption{{\bf  Longitudinal propagation through the channel.} 
    Spatially averaged exciton density $\bar n(x,t)$ in the (a) classical and (b) quantum-corrected descriptions. 
    (c) Difference $\bar{n}_{\rm qc} - \bar{n}_{\rm cl}$, showing the reduction in density farther along the channel when the quantum correction is included.
    The color bars in (a)-(c) are in units of $\mu$m$^{-2}$.
    (d) Time evolution of exciton density at $x=0.25$, $0.5$, and 1 $\mu$m down the channel. Solid curves show the classical result, and dashed curves show the quantum-corrected result.}
    \label{fig:2}
\end{figure}

\textit{Model}. We describe the exciton gas by its Wigner quasidistribution $f_{\rm W}(\mathbf r,\mathbf p,t)$. 
In the Hartree approximation, excitons experience the self-consistent potential $V(\mathbf r,t)=V_{\rm ext}(\mathbf r,t)+V_0n(\mathbf r,t)$, where $V_{\rm ext}$ is the external potential, $n$ is the exciton density, and $V_0$ is the contact interaction strength. 
Starting from the quantum many-body description, we derive the Wigner equation and supplement it with relaxation-time terms for momentum-relaxing and exciton-exciton scattering, as detailed in Ref.~\cite{SM}. 
We assume an exciton lifetime much longer than the propagation time studied below, and neglect particle decay.
To order $\hbar^2$, the resulting Wigner-Boltzmann equation reads
\begin{align}
\label{eq:Wigner-Boltzmann}
&\partial_t f_{\rm W}+\frac{\mathbf p}{m}\cdot\nabla f_{\rm W}
-\nabla V \cdot\nabla_{\mathbf p}f_{\rm W}
+\frac{\hbar^2}{24}
\partial_{i j k}V 
\partial_{p_i p_j p_k}f_{\rm W} \notag \\
&=\frac{\bar{f}_{\rm W}^{\,0}-f_{\rm W}}{\tau_p}
+\frac{\bar{f}_{\rm W}-f_{\rm W}}{\tau_{\rm XX}}
+O(\hbar^4).
\end{align}
Here $\nabla$ and $\partial_i$ act on real space coordinate $\mathbf{r}$, while $\nabla_{\mathbf p}$ and $\partial_{p_i}$ act on momentum $\mathbf{p}$.
The repeated Cartesian indices are summed. 
$m$ is the exciton mass,
$\bar{f}_{\rm W}$ is the local equilibrium Wigner function at given drift velocity $\mathbf u$,
and $\bar{f}_{\rm W}^0=\bar{f}_{\rm W}(\mathbf{u}=0)$ is its zero-drift counterpart.
Exciton--exciton scattering conserves density and momentum, whereas scattering on phonons and disorder conserves density but relaxes momentum.

At a fixed, spatially uniform temperature $T$, the local-equilibrium Wigner function is a shifted quantum Maxwellian,
\begin{equation} \label{eq:barF}
\bar{f}_{\rm W}=\frac{n_0\beta}{2\pi m}\exp^\star F
=\frac{n_0\beta}{2\pi m}e^F
\left[1-\frac{\hbar^2}{8}D(F)\right]+O(\hbar^4),
\end{equation}
where $F=\beta[A(\mathbf r,t)-|\mathbf p-m\mathbf u|^2/(2m)]$, $\beta=(k_{\rm B}T)^{-1}$, and $n_0$ is a constant reference density. 
Here $\exp^\star$ denotes the Moyal star-exponential, expanded to order $\hbar^2$ \cite{Jungel2009}.
The field $A$ is fixed by the normalization  $n=\int {\rm d}^2p f_{\rm W}= \int {\rm d}^2p \bar{f}_{\rm W}$, 
where the second equality follows from the vanishing density moment of the nonequilibrium correction $\delta f_{\rm W} = f_{\rm W} - \bar{f}_{\rm W}$.
Expanding $A=A^{(0)}+\hbar^2A^{(2)}+O(\hbar^4)$ gives $A^{(0)}=k_{\rm B}T\ln(n/n_0)$. 
The expressions for $A^{(2)}$ and $D(F)$ are given in Ref.~\cite{SM}.
We restrict the resulting hydrodynamic closure to irrotational flow, $\nabla\times\mathbf u=0$.

We define the exciton hydrodynamic velocity as the first moment of the Wigner function, $n\mathbf u=\int d^2p\,(\mathbf p/m)f_{\rm W}$.
Taking the zeroth and first moments of Eq.~\eqref{eq:Wigner-Boltzmann} then gives
\begin{equation}
\partial_t n+\nabla\cdot(n\mathbf u)=0,
\end{equation}
\begin{equation}
\partial_t(nu_i)+\partial_j(nu_i u_j+P_{ij})
+\frac{n}{m}\partial_i V
=-\frac{nu_i}{\tau_p},
\end{equation}
where $P_{ij}=\int {\rm d}^2p\,(p_i-mu_i)(p_j-mu_j)f_{\rm W} /m^2$ is the pressure tensor. 
The explicit $\hbar^2$ term in Eq.~\eqref{eq:Wigner-Boltzmann} vanishes upon taking these two moments, so that the quantum effects enter the momentum equation through $P_{ij}$.

We separate the pressure tensor into its local-equilibrium and nonequilibrium parts, $P_{ij}=P^{\rm eq}_{ij}+\Pi_{ij}$. 
Evaluating the equilibrium part with the normalization above, the isotropic contributions of order $\hbar^2$ cancel. 
We obtain $P^{\rm eq}_{ij}=(nk_{\rm B}T/m)\delta_{ij}+P^Q_{ij}$, where
\begin{equation}
P^Q_{ij}=-\frac{\hbar^2n}{12m^2}\partial_i\partial_j\ln\frac{n}{n_0}.
\end{equation}
The interaction force is already contained in the self-consistent potential $V=V_{\rm ext}+V_0n$. 
The quantum pressure enters the first-moment equation through its divergence, which can be expressed in terms of the Bohm-type potential $V_{\rm Q}$ \cite{BarlettiCintolesi2012,Jungel2009}:
\begin{equation}
\label{eq:Bohm_potential}
\partial_jP^{\rm Q}_{ij}=\frac{n}{m}\partial_i V_{\rm Q}, \qquad
V_{\rm Q}=-\frac{\hbar^2}{6m}\frac{\nabla^2\sqrt n}{\sqrt n}.
\end{equation}
The nonequilibrium part of the pressure tensor follows from a Chapman–Enskog expansion of the kinetic equation around $\bar{f}_{\rm W}$.
To first order in the hydrodynamic gradients, and within the linear-drift approximation for momentum-relaxing scattering, $\Pi_{ij}=\Pi^{\rm cl}_{ij}+\Pi^Q_{ij}$.
The classical viscous contribution is
\begin{equation}
\Pi^{\rm cl}_{ij}
=-\eta\left(\partial_i u_j+\partial_j u_i-\delta_{ij}\nabla\cdot\mathbf u\right), \qquad
\eta=\frac{nk_{\rm B}T}{m}\tau_{\rm eff},
\end{equation}
where $\tau_{\rm eff}=(\tau_p^{-1}+\tau_{XX}^{-1})^{-1}$. 
The leading quantum correction to the viscous stress is
\begin{equation}
\label{eq:PiQ}
\Pi^Q_{ij}
=\frac{\hbar^2\tau_{\rm eff}}{6m^2}\,
\partial_k \left[
n\left(\partial_i\partial_j u_k-\frac{\delta_{ij}}{2}\nabla^2 u_k\right)
\right].
\end{equation}
The derivation of both terms is given in Ref. \cite{SM}.

\begin{figure}
    \centering
    \includegraphics[width=0.99\linewidth]{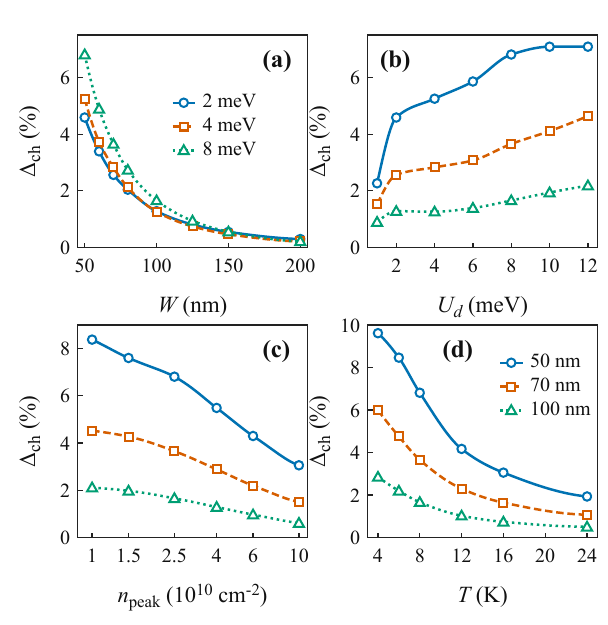}
    \caption{\textbf{Quantum correction impact versus geometry and excitation parameters.}
(a) Dependence of the relative channel-population difference (in percent) $\Delta_{\rm ch}=100(N_{\rm ch}^{\rm cl}-N_{\rm ch}^{\rm qc})/N_{\rm ch}^{\rm cl}$
at $t=50$ ps on channel width $W$ for three potential depths $U_d$.
Widening the channel weakens the transverse density gradients and reduces the Bohm contribution.
(b) Dependence on $U_d$ for three channel widths.
A deeper potential confines the excitons more strongly and enhances the correction.
(c) Dependence on the initial peak density $n_{\rm peak}$ for the same widths.
Increasing $n_{\rm peak}$ strengthens the interaction-driven classical pressure relative to the Bohm stress.
(d) Dependence on temperature $T$ for the same widths.
Increasing $T$ similarly strengthens the thermal pressure relative to the Bohm stress.
The legend in panel (d) also applies to panels (b) and (c).}
    \label{fig:3}
\end{figure}

\begin{figure}
    \centering
    \includegraphics[width=0.99\linewidth]{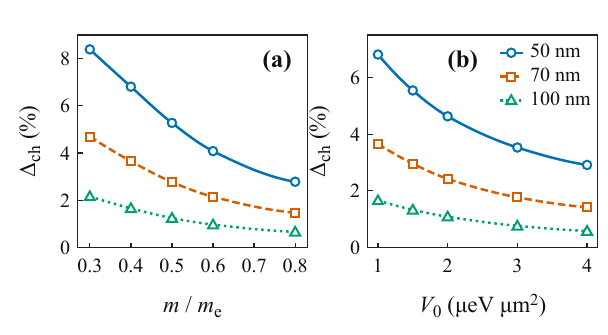}
    \caption{{\bf Quantum correction impact versus material parameters.}
The relative channel-population difference $\Delta_{\rm ch}$ is evaluated at $t=50$ ps for channel widths $W=50$, $70$, and $100$ nm.
(a) Dependence on the exciton mass $m$. A lighter mass increases the relative importance of the Bohm stress.
(b) Dependence on the exciton--exciton interaction strength $V_0$. Stronger interactions increase the classical pressure and reduce the relative quantum correction.}
    \label{fig:4}
\end{figure}

\textit{Results}. A visible quantum correction requires short density-variation scales and relatively weak classical pressure.
These requirements compete with the assumptions of the hydrodynamic description.
If the density varies over a local length $L$, the classical force per exciton is of order $(k_{\rm B}T+V_0n)/L$, whereas the Bohm force scales as $\hbar^2/(mL^3)$.
Lowering $n$ therefore weakens the interaction contribution but leaves the thermal contribution. 
Instead, reducing $L$ enhances the relative Bohm force more effectively.
We create a short transverse variation scale by using a smooth potential well that funnels a finite exciton cloud into a channel of width $W$.
The scale $L$ describes the resulting density profile and is not necessarily equal to $W$.
For the Hartree closure, we require $N_0=\pi n_{\rm peak}r_0^2\gg1$, where $N_0$ is the initial number of excitons, $n_{\rm peak}$ is the peak density of the Gaussian cloud, and $r_0$ is its $1/e$ radius.
This condition excludes the few-particle regime in which a smooth mean-field density is not meaningful.
Exciton--exciton collisions must establish local equilibrium faster than momentum relaxation, so $\tau_{\rm XX}\ll\tau_p$.
The exciton--exciton mean free path $\ell_{\rm XX}=\sqrt{k_{\rm B}T/m}\,\tau_{\rm XX}$ must be small compared with the transverse variation scale.
We use $\tau_{\rm XX}(n)=\hbar^3/(nmV_0^2)$ from Ref.~\cite{MantsevichGlazov2024}.
Finally, the nondegenerate Maxwellian requires $\hbar^2n/(mk_{\rm B}T)\ll1$, while the spatial expansion in $\hbar^2$ requires $\lambda_T^2|\nabla^2 \ln n|\ll1$, where $\lambda_T=\hbar/\sqrt{mk_{\rm B}T}$ is the thermal de Broglie length.
For parameters representative of TMD monolayers, quantum corrections have a negligible effect on the free expansion of an exciton cloud.
We therefore choose the following parameters: $m=0.4m_e$, $T=8$ K, $n_{\rm peak}=2.5\times10^{10}$ cm$^{-2}$, $V_0=1000$ meV nm$^2$, $\tau_p=1$ ns, $r_0=200$ nm, $W=50$ nm, and $U_d=8$ meV.
These give the initial values $N_0\simeq31$, $\tau_{\rm XX}\simeq0.50$ ps, and $\ell_{\rm XX}/W\simeq0.17$.

The external potential has a Gaussian transverse profile,
\begin{equation}
V_{\rm ext}(x,y)=-U_d g(x)
\exp\!\left[-4\ln 2\,\frac{y^2}{w^2(x)}\right].
\label{eq:channel_potential}
\end{equation}
Here $U_d$ is the well depth, while $w(x)$ narrows smoothly from the funnel-mouth width $w_m=400$ nm to the channel width $W$. 
Both widths are defined at half maximum. 
The function $g(x)$ switches on the confinement at the entrance. 
The longitudinal forms of $g(x)$ and $w(x)$ used in the simulations are given in the Supplemental Material~\cite{SM}. 
We start from a finite Gaussian cloud,
\begin{equation}
n(x,y,0)=n_{\rm peak}
\exp\!\left[-\frac{(x-x_c)^2+y^2}{r_0^2}\right],
\label{eq:initial_cloud}
\end{equation}
$\mathbf{u}(x,y,0)=0$, with pump centre $x_c=-0.34\,\mu{\rm m}$.

The funnel-shaped confinement is sketched in Fig.~\ref{fig:1}(a). 
We denote by $n_{\rm cl}(x,y,t)$ the density obtained from the classical hydrodynamic equations, including the interaction force, nonlinear convection, and classical viscosity. 
The quantum-corrected density $n_{\rm qc}(x,y,t)$ is calculated with the same initial condition and potential, but also includes the equilibrium $\hbar^2$ pressure term in Eq.~\eqref{eq:Bohm_potential}. 
The nonequilibrium quantum-viscous term in Eq.~\eqref{eq:PiQ} is omitted, since its contribution is negligible for these parameters.
At $t=50$ ps, $n_{\rm qc}$ forms a stream along the channel, as shown in Fig.~\ref{fig:1}(b).
The difference $n_{\rm qc}-n_{\rm cl}$ [Fig.~\ref{fig:1}(c)] is positive near the funnel entrance and negative downstream: the Bohm term reduces the transfer of excitons into the narrow channel. 

To track propagation along the channel, we define the spatially averaged density $\bar{n}_\alpha(x,t)=\int {\rm d}x' {\rm d}y\,G_\sigma(x-x')G_\sigma(y)n_\alpha(x',y,t)$, where $\alpha={\rm cl,qc}$ and $G_\sigma(s)=\exp[-s^2/(2\sigma^2)]/(\sqrt{2\pi}\sigma)$. 
The Gaussian width corresponds to a spatial resolution of $250$ nm at full width at half maximum. 
Although this resolution cannot distinguish the transverse profile of the 50 nm channel,$\bar{n}(x,t)$ retains its longitudinal evolution and provides a model for the spatially and time-resolved PL signal.
Figures~\ref{fig:2}(a) and \ref{fig:2}(b) show that density builds up at progressively more distant positions in both descriptions. 
Their difference, $\bar n_{\rm qc}-\bar n_{\rm cl}$ [Fig.~\ref{fig:2}(c)], reveals a reduced downstream density in the quantum-corrected case. 
The time traces at three positions [Fig.~\ref{fig:2}(d)] show the evolution of this difference during propagation.

We quantify the effect by the channel population $N_{\rm ch}^{\alpha}(t)=\int_{\rm ch} {\rm d}^2r\,n_\alpha(\mathbf r,t)$, where the integration covers the narrow downstream section, $0.05<x<1.65~\mu{\rm m}$ and $|y|<W/2$. Its relative reduction is $\Delta_{\rm ch}=100(N_{\rm ch}^{\rm cl}-N_{\rm ch}^{\rm qc})/N_{\rm ch}^{\rm cl}$, evaluated at $t=50$ ps in Fig.~\ref{fig:3}. 
The Bohm force contains third-order spatial derivatives of the exciton density, whereas the classical pressure force contains first-order derivatives.
Widening the channel makes the transverse density profile smoother and  thus reduces the impact of quantum corrections [Fig.~\ref{fig:3}(a)]. 
At fixed width, a deeper potential confines the stream more strongly and sharpens its transverse profile, enhancing the correction [Fig.~\ref{fig:3}(b)].
Increasing the initial density strengthens the interaction force relative to the Bohm force [Fig.~\ref{fig:3}(c)], while increasing temperature similarly strengthens the thermal pressure [Fig.~\ref{fig:3}(d)]. Both therefore reduce $\Delta_{\rm ch}$.

Figure~\ref{fig:4} shows the dependence of $\Delta_{\rm ch}$ on the exciton mass and interaction strength. A smaller mass increases the Bohm force relative to the classical thermal and interaction forces, giving a larger correction [Fig.~\ref{fig:4}(a)]. Increasing $V_0$ has the opposite effect: it strengthens the classical interaction force, whereas the Bohm term has no explicit dependence on $V_0$ [Fig.~\ref{fig:4}(b)]. In both scans, the correction remains strongest for the narrowest channel. 
The exciton--exciton relaxation time $\tau_{xx}(n)$ is recalculated at every point, rather than being fixed as $m$ or $V_0$ changes.

\textit{Conclusion}.
We derived hydrodynamic equations for interacting excitons from the Wigner--Boltzmann equation, retaining the equilibrium and nonequilibrium quantum corrections of order $\hbar^2$.
Propagation through a narrow potential channel sharpens the transverse density profile of the exciton cloud, enhancing the effect of the Bohm-type quantum pressure. 
This produces an appreciable change in the channel population and its longitudinal density evolution. 
The effect persists across a range of channel geometries and material parameters.

\textit{Acknowledgements}.
This work is supported by DST-RSF project number DST/INT/RUS/RSF/P-97/2025 and Russian Science Foundation project 25-42-01019.

\twocolumngrid
\bibliography{RefPRL}
\end{document}